\documentclass[aps,prl,twocolumn,superscriptaddress,amsmath,amssymb,floatfix]{revtex4-2}
\usepackage[T1]{fontenc}
\usepackage{graphicx}
\usepackage{tikz}
\usepackage{bm}
\usepackage[hidelinks]{hyperref}

\usepackage{xcolor}
\begin{document}
\title{When Reading Clicks: Seed Boundaries and Finite-Threshold Scaling on Text Hypergraphs}
\author{Xiang-Yu Jia}
\email{xiangyujia@bjtu.edu.cn}
\affiliation{School of Systems Science, Beijing Jiaotong University, Beijing 100044, China}
\author{Yi-Xin Cao}
\affiliation{School of Languages and Communication Studies, Beijing Jiaotong University, Beijing 100044, China}
\author{Xiao-Yong Yan}
\email{yanxy@bjtu.edu.cn}
\affiliation{School of Systems Science, Beijing Jiaotong University, Beijing 100044, China}
\date{\today}
\begin{abstract}
We model learning from context as bootstrap percolation on text hypergraphs: a unit is learned once it is the sole unknown in $k$ sentences. Across 30 languages, seeding the most frequent characters or subwords triggers a tipping-point jump. With a broad seed boundary, early activation and failure cancel, leaving an $O(1/k)$ correction; with a sharp one, seeds cannot fail while outside units activate early and feed back. The critical expected count lies below $k$ by a fraction $b^*(\Gamma)/\sqrt{k}$, with $b^*$ set solely by the cascade gain $\Gamma$; blurring the boundary drives a parameter-free crossover to $1/k$.
\end{abstract}
\maketitle

Many readers know the moment when reading ``clicks'': with few characters known, every sentence is an obstacle; beyond some number, the text suddenly opens up. Skilled readers know tens of thousands of words, most of them inferred from context rather than taught~\cite{Nagy1985,Swanborn1999}. The more one knows, the more context there is for inference, so learning should accelerate; but smooth acceleration cannot explain a sudden click.

Idealized, such inference has a threshold: an unknown character can be inferred only when every other character of its sentence is known, and each character learned can leave further sentences with a single unknown. In bootstrap percolation a node becomes active once enough of its neighbors are active~\cite{Chalupa1979}; on random networks the active fraction jumps at a critical point near which the mean avalanche size diverges, a hybrid transition~\cite{Pittel1996,Goltsev2006,Dorogovtsev2006,Baxter2010}. On hypergraphs a node may activate when enough neighbors are active~\cite{Kang2015,Kang2024} or when it is the last inactive node of a hyperedge~\cite{Morrison2021} (see also~\cite{Antelmi2021,Wang2026}). The latter is the peeling decoder of erasure codes, whose threshold is computed exactly by density evolution, which tracks the unknown fraction round by round~\cite{Luby2001,Richardson2008}, a method also used in a model of learning skills from random text~\cite{Liao2025}. Vocabulary-learning models also show transitions~\cite{Reisenauer2013} and explosive growth~\cite{Stella2018}.

We view a text as a hypergraph whose nodes are character types and whose hyperedges are sentences. A sentence is clean for an unknown character if every other character in it is known; clean sentences are its evidence. The reader accepts a character once it has $k$ clean sentences. We call this rule, which extends that of Ref.~\cite{Morrison2021} to $k$ hyperedges (the strong sense of Ref.~\cite{Kang2024}), the $k$-sentence rule, and $k$ the reader's caution. An ideal reader starts from the most frequent characters, the seeds, so the known set has a sharp edge, the seed boundary. In texts of 30 languages, counted in characters or subwords, learning jumps at a tipping point. Intuitively, the jump comes when the next unit expects $k$ clean sentences, an estimate needing only sentence frequencies and lengths. Shuffled texts keep just these, yet jump earlier: the seed boundary lowers the critical expected count by a fraction decaying as $1/\sqrt{k}$, with a coefficient set by the cascade gain alone; blurring the boundary reduces the finite-threshold correction to order $1/k$, along a parameter-free crossover. Where learning starts thus sets the order of the finite-threshold correction, in threshold cascades seeded by rank. In real texts, within-sentence structure also shifts the tipping point, earlier or later depending on the counting unit.

\textit{Learning from context is a phase transition on text}---The reader initially knows the $v_0$ most frequent characters (by total count). Each character inferred can leave a sentence that had two unknowns with one, allowing another inference, so learning cascades [Fig.~1(a)]. The ideal reader accepts a character as soon as the rule is met and never errs or forgets (relaxations in Table S7 of the Supplemental Material~\cite{SM}, hereafter SM); the rule is monotone, so the final learned set does not depend on the order of learning and can be computed exactly. We take $k=8$, comparable to the encounter numbers discussed for incidental word learning, although those studies count every encounter~\cite{Uchihara2019,Webb2007,Pellicer2010,Waring2003}. On about 30,000 clauses of modern Chinese news, raising the seeds from 226 to 227 characters makes the learned fraction jump from 1\% to 45\% [Fig.~1(b)]. The smallest number of seeds at which this jump occurs is the tipping point $v^*$. On large random hypergraphs with this text's distributions of sentence length and sentence frequency (the number of sentences containing a character), the jump becomes the hybrid transition of bootstrap percolation (SM Sec.~8).

\begin{figure*}[tb]
\includegraphics[width=\textwidth]{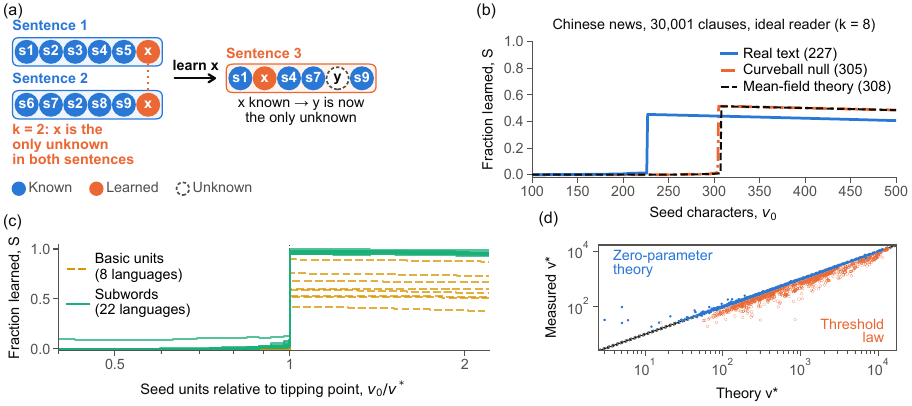}
\caption{Learning from context cascades and jumps at a tipping point. (a) The $k$-sentence rule ($k=2$): a unit is learned once it is the only unknown in $k$ sentences. (b) Fraction $S$ of unknown characters learned by the ideal reader on Chinese news (30,001 clauses, $k=8$) versus the number $v_0$ of seed characters. The real text jumps at 227, one Curveball-shuffled text at 305 (median of 100: 307); mean-field theory (units drawn independently by occurrence share) gives 308, zero-parameter theory 298. $S$ excludes the seeds, hence its slow decline after the jump. (c) $S$ versus $v_0/v^*$ in 30 languages (about $10^5$ sentences, $k=8$): 8 in basic units (dashed), 22 in 4,000 subwords (solid). (d) Measured tipping points of shuffled texts versus theory: 1,180 cases from 96 subword texts at several lengths and $k=2,4,8,12$. Open, threshold law (median error 32\% over the 96 texts); filled, zero-parameter theory (1.5\%; 4 cases with predicted $v^*\le6$ far off); dashed, $\pm10\%$.}
\label{fig1}
\end{figure*}

\textit{Counted in units of finite inventory, texts in 30 languages jump}---Is the jump general? Not in words: in news, Wikipedia, and web texts of 30 languages and 14 scripts from the Leipzig Corpora Collection~\cite{Goldhahn2012}, about $10^5$ sentences each, no text of the 27 languages with a word unit jumps (Appendix~G; SM Fig.~S1). Word types are unbounded, and most occur in fewer than $k$ sentences. Units of finite inventory restore the jump. Eight scripts are counted in basic units: Chinese characters, Japanese kanji and kana, Korean syllable blocks, Amharic syllables, and the grapheme clusters of the other four scripts. Counted in their few dozen letters, the 22 alphabetic languages would jump on very short texts, so we use 4,000 subwords from byte-pair encoding, which repeatedly merges the most frequent adjacent pieces~\cite{Sennrich2016}. Every text then jumps in a single step [Fig.~1(c)]. We call all of these units. Units of finite inventory recur throughout long texts~\cite{Lu2013,Gerlach2013,Deng2014}, so the text length needed for the jump grows roughly in proportion to $k$ (SM Sec.~2).

\textit{The intuitive threshold law overestimates the tipping point by 32\%}---Can the tipping point be computed from text statistics alone? To isolate sentence frequencies and sentence lengths (unit types per sentence), we shuffle texts with the Curveball algorithm~\cite{Strona2014,Carstens2015}, which keeps every unit's sentence frequency and every sentence's length and changes only which units share a sentence. The intuitive estimate is a threshold law: working down the frequency ranks, the cascade continues while the next unit expects at least $k$ clean sentences; near the tipping point this expectation grows with the number of known units, so the tipping point is where it first reaches $k$. On 96 shuffled subword texts (Leipzig and United Nations corpora~\cite{Goldhahn2012,Ziemski2016}) the law overestimates the tipping point by a median of 32\% [Fig.~1(d)]. At the actual tipping point the next unit expects only $k/\lambda$ clean sentences, about five of eight at $k=8$ (median $\lambda=1.56$).

\textit{A seed boundary amplifies the advance due to fluctuations}---Why does the threshold law overshoot? It treats each unit's number of clean sentences as equal to its expectation. In fact the number fluctuates, by about $1/\sqrt{k}$ in relative terms: a unit expecting slightly fewer than $k$ clean sentences may be learned early, and one expecting slightly more may fail. If units on both sides of the threshold could gain or lose in this way, as with a broad seed boundary, the two biases would largely cancel, leaving a correction of order $1/k$. But the seed list ends abruptly at rank $v_0$, and at the tipping point the threshold falls exactly on this seed boundary. Units inside are already known, and fluctuations cannot affect them; units just outside, if learned early by chance, make more sentences clean and push the cascade forward [Fig.~2(a)]. Fluctuations are thus truncated on one side, leaving a correction of order $1/\sqrt{k}$.

\begin{figure*}[tb]
\includegraphics[width=\textwidth]{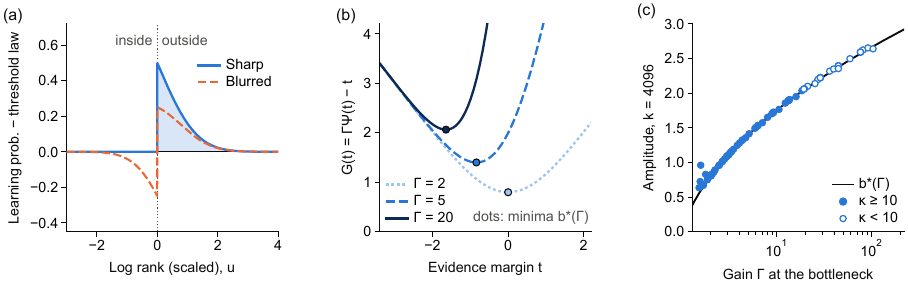}
\caption{A seed boundary amplifies the advance due to fluctuations. (a) Learning probability minus the threshold-law step versus scaled log rank $u$ (Appendix~B). With the most frequent units as seeds (sharp boundary), the difference lies only outside the boundary (shaded); with a blurred boundary it lies on both sides and partly cancels. (b) Self-consistency: a halted cascade solves $G(t)=\Gamma\Psi(t)-t=b$ ($\Gamma=2,5,20$), $b$ being the bottleneck's deficit and $t$ its margin after feedback, in window units, and $\Psi$ the total early learning outside the boundary (Appendix~B). Below the minimum $b^*(\Gamma)$ no solution remains: the cascade takes off. (c) Amplitude of the correction versus the gain $\Gamma$ at the bottleneck: zero-parameter correction at $k=4096$ minus the $1/(2k)$ term, times $\sqrt{k}$ (Appendix~C), for seven families of synthetic hypergraphs. Line, $b^*(\Gamma)$, approached for $\Gamma\ge2$; open symbols, $\kappa<10$ (Appendix~B).}
\label{fig2}
\end{figure*}

The size of the correction is set by the gain $\Gamma$ of the cascade: when the occurrence share of known units grows by 1\% (relative), that of units expecting at least $k$ clean sentences grows by $\Gamma$\%; for $\Gamma>1$ the cascade sustains itself. The hardest step is the unit just outside the seed boundary, the bottleneck. Writing the feedback near the bottleneck as a self-consistency equation, as in density evolution with degree-based seeding~\cite{Amini2010,SnyderJ2022}, and finding where the cascade can no longer halt (Appendix~B) gives the closed form
\[\ln\lambda\approx\frac{1}{2k}+\frac{b^*(\Gamma)}{\sqrt{k}},\]
where $1/(2k)$ reflects the discreteness of the clean-sentence count, independent of the boundary, and $b^*(\Gamma)$ is the mean of the top $1/\Gamma$ of a standard normal distribution [Fig.~2(b)]. With gain $\Gamma$, feedback sustains the cascade once the luckiest $1/\Gamma$ of the units at the boundary are learned early, and as all of them feed back, the relative saving of evidence is their mean relative fluctuation. The same quantity is the conditional value at risk in finance~\cite{Rockafellar2000} and the intensity of truncation selection in quantitative genetics~\cite{Falconer1996}. The formula has no adjustable parameter, $\Gamma$ following from sentence frequencies and lengths; at $k=8$ its digamma form (Appendix~B) gives $\lambda=1.61$, against 1.56 measured.

The closed form linearizes the self-consistency equation near the bottleneck; solving it in full numerically gives the zero-parameter theory (Appendix~A). From sentence frequencies and lengths alone, it computes the tipping points of 31 shuffled texts (30 languages and the Chinese news) with a median error of 1.1\% at $k=8$, and of 1.5\% over the 1,180 cases [Fig.~1(d)]. Texts reach only $k=12$, so we push $k$ to 4096 on seven families of synthetic hypergraphs (SM Sec.~6). At $k=4096$ the zero-parameter corrections, minus the $1/(2k)$ term and times $\sqrt{k}$, all fall on the closed-form curve $b^*(\Gamma)$, within about 2\% for $\Gamma\ge2$ [Fig.~2(c)]: the size of the correction is set by the gain at the bottleneck alone.

\textit{Blurring the boundary turns the $1/\sqrt{k}$ advance into $1/k$}---If the seed boundary is the cause, blurring it should weaken the effect in a computable way. We add a Gaussian perturbation of width $\tau$ to each unit's log rank and choose the seeds by the perturbed ranks [Fig.~3(a)]. Units on both sides of the boundary can now gain or lose by chance, and the benefit of one-sided truncation partly cancels. Blurring deepens the critical deficit less than the threshold-law deficit for the same seeds, the reference for $\lambda$, so the excess due to finite $k$ shrinks. It depends on the ratio $x=\alpha\tau\sqrt{k}$ of boundary width to fluctuation window ($\alpha$, the rank--frequency slope; Appendixes~B and~C):
\[\ln\lambda\approx\frac{1}{2k}+\frac{b^*(\Gamma)}{\sqrt{k}}\,f(x),\qquad f(x)=\sqrt{1+x^2}-x .\]
In window units, the rank perturbation (width $x$) and the clean-sentence fluctuation (width 1) add in quadrature to $\sqrt{1+x^2}$; the threshold law has the perturbation alone, so the excess is $\sqrt{1+x^2}-x$. For $x\gg1$, $f\approx1/(2x)$ and the correction is of order $1/k$. On synthetic hypergraphs with $\Gamma\approx2$--20 and $k=64$--4096, the zero-parameter corrections collapse onto $f(x)$ with median deviations of 1\%--3\% [Fig.~3(b)], and the local exponent of their decay with $k$ rises from 1/2 to 1, within a median of 0.01 of the prediction [Fig.~3(c)]. Running the $k$-sentence rule directly on 288 instances ($\Gamma\approx2$--20, $k=8$--256) gives the same shape: with one $k$-independent shift fitted per ensemble and boundary width (Appendix~D), the fitted amplitude is 0.97 of the prediction (Appendix~C; SM Sec.~7).

\begin{figure*}[tb]
\includegraphics[width=\textwidth]{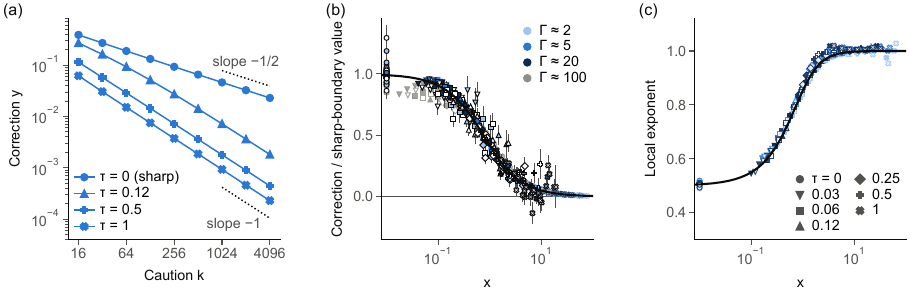}
\caption{Blurring the boundary turns the $1/\sqrt{k}$ advance into $1/k$. (a) Zero-parameter correction $y$ (remainder subtracted; Appendix~C) versus $k$ for several boundary widths $\tau$ on one synthetic hypergraph ($\Gamma\approx5.6$): slope $-1/2$ for a sharp boundary ($\tau=0$), turning to $-1$ as it widens. (b) Correction divided by the sharp-boundary prediction $b^*(\Gamma)\sqrt{\psi'(k)}\approx b^*(\Gamma)/\sqrt{k}$ versus $x$. Points, zero-parameter theory ($k=16$--4096; $\Gamma\approx100$ not yet asymptotic); points with error bars, direct runs of the rule ($\Gamma\approx2$--20), one $k$-independent shift subtracted per group; $\tau=0$ is drawn at the left edge. Line, $f(x)$. (c) Local exponent of the decay with $k$ versus $x$ ($\Gamma\approx2$--20); line, $\tfrac12[1+x/\sqrt{1+x^2}]$. Colors, $\Gamma$; symbols, $\tau$; open symbols, 30 draws per hyperedge.}
\label{fig3}
\end{figure*}

\textit{Within-sentence structure moves the tipping point of real texts}---Restoring within-sentence structure (which units tend to share a sentence) shifts the tipping point. At about $10^5$ sentences, all 22 subword languages jump earlier, with a median real-to-shuffled ratio of 0.81, whereas the 8 languages in basic units go either way (median 1.04). On the same sentences, the unit decides: Bengali, Hindi, Tamil, and Thai do not jump earlier in grapheme clusters, Tamil robustly later, but all jump earlier in subwords [Fig.~4(a)].

\begin{figure}[tb]
\includegraphics[width=\columnwidth]{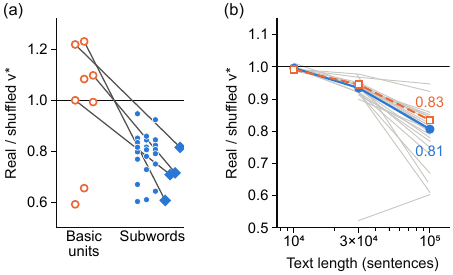}
\caption{Within-sentence structure moves the tipping point of real texts, in a direction that depends on the counting unit. (a) Ratio of real to shuffled tipping points ($k=8$, about $10^5$ sentences); below 1, the real text jumps earlier. Filled, subwords; open, basic units; lines join the two units of Bengali, Hindi, Tamil, and Thai (diamonds, subwords). (b) The ratio versus text length (22 subword languages; 12 measured at $10^4$ sentences): measured median (filled), structural-theory median (open, dashed), individual languages (gray).}
\label{fig4}
\end{figure}

Two within-sentence structures compete. One advances the tipping point: when a sentence containing an unknown unit has one other unknown, that other unit is, more often in real than in shuffled texts, itself close to being learned, so the cascade connects earlier. The other delays it: units of similar frequency crowd into the same sentences and block each other, by itself delaying the tipping point in 25 of the 30 languages, most strongly in scripts with long sentences and few units. In Chinese clauses, unknown characters cluster within words, so fewer independent conditions must hold for a clause to become clean; a two-layer theory adding the word level explains about three quarters of the advance (Appendix~F). A structural theory that keeps more within-sentence structure, also free of adjustable parameters, explains 83\% of the real-text advance in the 22 subword languages at about $10^5$ sentences (median over languages), reproduces its growth with text length [Fig.~4(b)], and almost always gives the observed direction where real and shuffled tipping points differ by at least 5\% (Appendix~F). What one reads also moves the tipping point: at equal total length, reading half of each of two genres rather than one raises the tipping point in English but lowers it in Chinese, a direction that mean-field theory reproduces in 12 of 13 combinations (SM Sec.~10).

Which characters are known also matters. On the Chinese news, an ideal reader with the 215 most frequent characters stalls; of the characters ranked 216--515, 15 trigger the jump when added alone, so 216 characters suffice, 11 fewer than in frequency order (SM Sec.~10).

\textit{The seed-boundary effect needs only a threshold of $k$ pieces of evidence and seeds chosen by rank}---Random graphs seeded by degree~\cite{Amini2010,SnyderJ2022} meet both; there the zero-parameter theory captures the $k$ dependence equally well, although at accessible $k$ the closed form is not yet asymptotic (Appendix~B). The leading term vanishes as the gain approaches 1; for gains near 100 the closed form applies only beyond $k\approx10^3$; and on dense hypergraphs in which the evidence for different units is strongly correlated, the theory fails (Appendixes~B and~E).

In this model a reading click is a computable phase transition on the text. For readers who learn from context, the click should come when their known characters reach the tipping point that the text sets for their caution: short of it, even the whole text should reveal few unknown characters; past it, reading on, a single further sentence can unlock many (SM Sec.~2). More broadly, threshold cascades seeded by rank, such as contagion that first reaches the most influential people, should take off while the expected evidence still falls short of $k$ by a fraction of order $1/\sqrt{k}$ set by the cascade gain alone.

\begin{acknowledgments}
This work was supported by the National Natural Science Foundation of China (Grant No. 72271019).
\end{acknowledgments}

X.-Y.J.: Conceptualization, methodology, software, formal analysis, investigation, visualization, writing--original draft. Y.-X.C.: Conceptualization, methodology, writing--original draft. X.-Y.Y.: Conceptualization, supervision, funding acquisition, project administration, writing--review and editing.

\section*{Data Availability}
Some of the data that support the findings of this article are openly available~\cite{Goldhahn2012,Ziemski2016,CommonCrawl2026,CBT2016,XGIdata,FIMIData}; data used only in the Supplemental Material are listed there~\cite{SM}. Texts extracted from Common Crawl and the primary-school Chinese textbooks~\cite{K12Textbook} are not redistributed because the original texts are protected by the publishers' copyright. The identifiers and scripts needed to reconstruct the Chinese news clauses (WARC file names, record offsets, URLs, clause offsets and SHA-256 digests), the sentence fingerprints and line numbers of the textbooks, and all code and derived data that support the findings of this article are available upon reasonable request from the authors.

\section*{Conflicts of Interest}
The authors declare no conflicts of interest. Restrictions on redistributing copyrighted source texts are described under Data Availability.

\section*{AI Use Disclosure}
The authors posed the problem, built the model, led the mathematical derivations and finalized the scientific interpretation; they checked the code, the numerical results and the cited sources, and take full responsibility for the content. Under their direction, generative AI tools were used for writing code and numerical-computation scripts, for checking derivations, and for language editing. The tool was Claude Code with Claude Opus models (Anthropic).

\bibliography{refs}

\section*{End Matter}

\textit{Appendix~A: Zero-parameter theory}---The closed form and crossover function approximate the following full self-consistency equation near the bottleneck. Units are ranked, and seeded, by decreasing sentence frequency (not total count; SM Sec.~4), $r=1,2,\dots$; $p_r$ is the fraction of sentences containing unit $r$, $w_r\propto p_r$ its occurrence share, $C(r)=\sum_{j\le r}w_j$, and $M$ the number of sentences. Given what is known, unit $r$ has approximately a Poisson number of clean sentences with mean $\mu_r$, equal to $Mp_r$ times the probability that the other units of a sentence containing $r$ are known, and is learned with probability $Q_k(\mu_r)=P[\mathrm{Pois}(\mu_r)\ge k]$. As shuffled texts keep only sentence frequencies and lengths, we compute this probability in the bipartite configuration model with these margins~\cite{Squartini2011,Saracco2015}: unit $r$ occurs in a sentence of length $s$ with probability $P_{rs}=\theta_r\eta_s/(1+\theta_r\eta_s)$, where $\sum_sn_sP_{rs}=p_r$, $\sum_rP_{rs}=s$, and $n_s$ is the fraction of sentences of length $s$. A unit thus occurs at most once per sentence. With $K_r$ the probability that unit $r$ is known ($K_r=1$ for seeds) and $\xi_s=\sum_rP_{rs}K_r/s$ the known share in sentences of length $s$, which are clean with probability about $\xi_s^{\,s-1}$,
\[K_r=Q_k(\mu_r),\qquad \mu_r=M\sum_sn_sP_{rs}\,\xi_s^{\,s-1}{:}\]
knowledge sets the expected numbers of clean sentences, and these set the learning probabilities. Iterating from the seeds to the fixed point gives the learned fraction, and the smallest seed set that triggers the jump gives the tipping point; no parameter is adjustable. For $k\to\infty$ at fixed $M/k$, $Q_k$ becomes a step, and the equations reduce to the threshold law $M\Phi(v^*)=k$, $M\Phi(v)$ being the expected number of clean sentences of the next unit when the first $v$ units are known.

\textit{Appendix~B: Closed form}---The closed form tells how much earlier than the threshold law the jump occurs, and what sets the advance. Near the bottleneck we assume that units are learned independently, that the clean probability $g$ depends on what is known only through the known occurrence share $\xi$, and that the profile is log-linear.

Three local slopes describe the profile: $\alpha=-d\ln p/d\ln r$ (decline of sentence frequency), $c=d\ln C/d\ln r$ (growth of the cumulative share), and $\sigma=d\ln g/d\ln\xi$ (sensitivity of the clean probability to the known share). The gain is $\Gamma=\sigma c/\alpha$: a 1\% relative increase of the known share raises the expected number of clean sentences by $\sigma$\%, which moves the threshold rank up by $\sigma/\alpha$\% and the learnable cumulative share by $\sigma c/\alpha$\%.

For $\mu$ near $k$, $Q_k(\mu)\approx\Phi_N(\sqrt{k}\ln(\mu/k))$, with $\phi$ and $\Phi_N$ the standard normal density and distribution function: fluctuations have a window of width $1/\sqrt{k}$ in $\ln\mu$. Let the bottleneck unit expect $\mu_v=k\,e^{-b/\sqrt{k}}$ clean sentences, so that $b$ is its evidence deficit in window units. Units outside the boundary, at scaled distance $u=\sqrt{k}\,\alpha(\ln r-\ln v)\ge0$, are learned with probability $\Phi_N(t-u)$, where $t=\sigma\sqrt{k}\,[\xi/C(v)-1]-b$ is the evidence margin of the bottleneck after feedback (negative values mean a remaining deficit).

Feedback closes the equation: units learned early raise the known share by $C(v)\,c\,\Psi(t)/(\alpha\sqrt{k})$, where $\Psi(t)=\int_0^\infty\Phi_N(t-u)\,du=t\,\Phi_N(t)+\phi(t)$ is the total early learning, so that
\[b=\Gamma\Psi(t)-t .\]
This balances the deficit against the feedback: with a solution the cascade halts; without one it takes off. For $\Gamma>1$ the right-hand side is smallest, $\Gamma\phi(t_0)$, at $\Phi_N(t_0)=1/\Gamma$, so the cascade takes off at
\[b^*(\Gamma)=\Gamma\,\phi\big(\Phi_N^{-1}(1/\Gamma)\big)=-E\big[Z\mid Z\le\Phi_N^{-1}(1/\Gamma)\big],\]
the mean of the top $1/\Gamma$ of a standard normal, since $\Psi(t)=E[(t+Z)_+]$. At criticality the units at the boundary are learned early with probability exactly $1/\Gamma$; for any fluctuation distribution, the same tangency gives the mean of its top $1/\Gamma$ tail. Replacing $\sqrt{k}\ln(\mu/k)$ by $[\ln\mu-\psi(k)]/\sqrt{\psi'(k)}$, with $\psi$ and $\psi'$ the digamma and trigamma functions, gives $\ln\lambda=[\ln k-\psi(k)]+b^*\sqrt{\psi'(k)}\approx1/(2k)+b^*/\sqrt{k}$.

The closed form needs three conditions. (i) $\Gamma\gtrsim2$: as $\Gamma\to1$ the leading term vanishes. On the seven synthetic families the zero-parameter amplitude at $k=4096$ is within about 2\% of $b^*$ for $\Gamma\ge2$ and up to 62\% above it for $\Gamma=1.5$--2; below 1.5 the jump at finite $k$ is weak. (ii) $\kappa=\sqrt{k}\,h/\Gamma\gg1$, with $h=\ln(1/g)$ at the bottleneck, so that the tail beyond the boundary, of width $h/\Gamma$ in $\ln\mu$, is much wider than the window $1/\sqrt{k}$; the median amplitude deviation is 3\% for $\kappa<1$ and 0.6\% for $\kappa=10$--30, and at $\Gamma\approx100$ ($h\approx3$), $\kappa=1$ needs $k\approx10^3$. (iii) $\Gamma$ is measured locally, within $\pm0.05$ decades; with mixed sentence lengths a $\pm0.15$ window raises the median deviation from 0.6\% to 5.3\%. Text values keep the $\pm0.15$ window of SM Sec.~4; with $\pm0.05$, $\lambda$ at $k=8$ is 1.63 instead of 1.61.

On ordinary graphs ($s=2$) the zero-parameter theory still gives the $k$ dependence, but the closed form is not asymptotic (measured $1/\sqrt{k}$ coefficient about 1.7--1.9 times $b^*$; SM Sec.~5). On shuffled texts the closed form's error for $k\ge8$ is about the shift $\delta$ of Appendix~D, whereas at $k=2$ linearization fails and the closed form is 13\% high.

\textit{Appendix~C: Crossover function}---When seeds are chosen by the perturbed log rank $\ln r+\tau Z$ ($Z$ standard normal), a unit at log rank $\ell$ is a seed with probability $\Phi_N((\ln v-\ell)/\tau)$, i.e., $\Phi_N(-u/x)$ in the coordinates of Appendix~B, where $x=\alpha\tau\sqrt{k}$ is the ratio of boundary width to fluctuation window. The seed share changes only at $O(\tau^2)$, equally in the threshold law, and the feedback integral becomes
\[H(t;x)=\int\Phi_N(u/x)\,\Phi_N(t-u)\,du=E[(t-D)_+],\]
with $D=xZ_1+Z_2\sim N(0,1+x^2)$: the rank perturbation (width $x$) and the clean-sentence fluctuation (width 1) are independent and add in quadrature to a width $\sqrt{1+x^2}$. Hence $H=\sqrt{1+x^2}\,\Psi(t/\sqrt{1+x^2})$, and the critical deficit at finite $k$ is $\sqrt{1+x^2}\,b^*$. The threshold law for the same seeding, which defines $\lambda$, has the perturbation but no clean-sentence fluctuation, hence a critical deficit $x\,b^*$; finite $k$ adds $b^*(\Gamma)f(x)$ with $f(x)=\sqrt{1+x^2}-x$. Replacing $\sqrt{k}$ by $1/\sqrt{\psi'(k)}$ gives
\[y\equiv\ln\lambda-[\ln k-\psi(k)]=b^*(\Gamma)\sqrt{\psi'(k)}\,f(x),\]
with $x=\alpha\tau/\sqrt{\psi'(k)}$. The local exponent $-d\ln y/d\ln k\approx\tfrac12[1+x/\sqrt{1+x^2}]$ rises from 1/2 to 1 around $x\approx1$, i.e., $k\approx1/(\alpha\tau)^2$. For $x\gg1$, $y\approx b^*/(2\alpha\tau k)$, within 7\% of the zero-parameter theory for $\Gamma\approx2$--5.

Comparisons subtract two $k$-independent terms: a remainder ($\le0.004$, theory minus formula at $k=16384$) from the half-step lag of the step map on finitely many units, and the shift $\delta$ of the direct runs (Appendix~D), fitted per ensemble and $\tau$ for $\Gamma\approx2$--20. Differences $y(k)-y(2k)$, free of the remainder, single out $f(x)$ as well (SM Sec.~7). With the amplitude fixed at 1, $f(x)$ gives $\chi^2/\mathrm{dof}=2.7$ (free amplitude: $0.969\pm0.010$, bootstrap over hypergraphs); $1/(1+2x)$ and $1/\sqrt{1+4x^2}$, with the same limits, give 5.9 and 8.3, and no crossover ($f\equiv1$) gives 63. At $\Gamma\approx100$, not yet asymptotic, no shape fits.

\textit{Appendix~D: Shift $\delta$}---The zero-parameter theory treats the clean-sentence counts of different units as independent. Direct runs on finite synthetic hypergraphs with 20 or 30 draws per hyperedge lie below it by a $k$-independent shift ($\delta$, runs minus theory, on average $-0.023$; SM Sec.~5), jumping slightly later without affecting the scaling tests. For Zipf exponents $\beta>1$, hubs present in 97.5\%--99.9\% of hyperedges leave units just outside the boundary 1.8\%--2.7\% fewer clean hyperedges than the configuration model gives; for $\beta<1$ the shift approaches about $-0.01$ roughly as $1/N$, with $N$ the number of units. Blurred boundaries ($\tau=1$) add $-0.01$ to $-0.05$ for $\Gamma\approx2$--5; other data sets are in SM Sec.~5.

\textit{Appendix~E: Background and real hypergraphs}---Without a seed boundary the correction differs: the giant $k$-core of a random graph appears at mean degree $k+(1+o(1))\sqrt{k\ln k}$~\cite{Pittel1996}. With uniform seeding and equal expected frequencies, $y$ also follows $1/\sqrt{k}$ for $k\le256$, because Poisson scatter in sentence frequencies lets the most frequent unseeded units be learned first, reintroducing a frequency-ordered boundary (SM Sec.~5); the signature of the mechanism is thus the coefficient $b^*(\Gamma)$ and the crossover in $x$, not $1/\sqrt{k}$ alone. On shuffled real hypergraphs from other domains~\cite{XGIdata,FIMIData} the theory's tipping points are early (median $-9$\%), and after a constant shift per data set five of six sparse ones have median errors within 10\%; in two dense ones~\cite{FIMIData}, clean counts are strongly correlated and the theory fails (SM Sec.~5).

\textit{Appendix~F: Theories of real-text structure}---In Chinese, a clause gives no evidence for either character of a word whose two characters are both unknown, so unknown characters cluster. The two-layer theory nests characters in words in clauses, takes the lexicon, word frequencies, and each clause's sequence of word lengths from the text, and randomizes only which word fills which slot of equal length; learning is exact within words and follows density evolution on a tree approximation between them (SM Sec.~9), as for random graphs built from given subgraphs~\cite{Karrer2010,Hackett2011}. A clause becomes clean once about 6.75 other words, plus the character's partner in its own word, are known, rather than about 12.7 other characters; the tipping point of the Chinese news falls from 308 (mean field) to 246 (real text: 227).

The structural theory adds in turn each unit's number of unknown partners per sentence, pairs of unknown units in a sentence, and the members of short sentences (at most 10 units, at least three of them unknown), explaining 0.57, 0.79, and 0.83 of the advance in the 22 subword languages at about $10^5$ sentences (medians over languages). In the 59 cases (31 texts, three lengths, $k=8$, $v^*\ge10$) where real and shuffled tipping points differ by at least 5\%, its direction agrees with the measurement in 57, including 8 of the 10 in which the real text jumps later (SM Sec.~9).

On the same sentences, each against 100 shuffled versions, Bengali, Hindi, Tamil, and Thai give ratios of 1.00--1.23 in basic units and 0.61--0.82 in subwords (letter-versus-subword pairs for 21 of the 22 alphabetic languages, on other random subsets: SM Sec.~9). A second-order theory, exact for sentences with one other unknown and mean-field beyond, gives at $k=8$ the observed direction for the subword advances of all four languages and the basic-unit delays of Hindi, Tamil, and Thai, and 1.00 for Bengali basic units, as measured. In scripts with long sentences and few units, units of similar frequency crowd into the same sentences and delay the jump, which no other structure offsets (SM Sec.~9).

\textit{Appendix~G: Words}---With all word types as the denominator, rare words that never reach $k$ sentences hide the jump. Restricted to learnable words, the $k$-core of the hypergraph~\cite{Cooper2004,Molloy2005,BianconiK2024}, words also have a tipping point, reached at a text length proportional to $k$ (SM Fig.~S2), but at a high cost: on Leipzig Chinese news clauses, words need about 8 times the text that characters need, and in English about 24 times that of 4,000 subwords.

\nocite{Jieba,HFTokenizers,Harris2020,Virtanen2020,Lam2015,Parisi2015,FIMI2004,XGINdcSubstances,Benson2018,XGIBiochemCocitations,Nakajima2025,XGIRecipeRec,Tian2022,XGIThreadsAskUbuntu,XGITagsAskUbuntu,XGIEventernotePlaces,XGIEventernoteEvents,Brijs1999,XGICongressBills,Fowler2006,Fowler2006SocNet,XGIHouseBills,Chodrow2021,XGISenateBills,XGIKaggleCooking,Amburg2020,XGICsCocitations,XGIEmailEu,Yin2017,Leskovec2007,Geurts2003}
\clearpage
\onecolumngrid
\pagestyle{empty}
\foreach \smpage in {1,...,23}{%
\clearpage\thispagestyle{empty}\null
\begin{tikzpicture}[remember picture,overlay]\node[inner sep=0pt] at (current page.center){\includegraphics[page=\smpage]{sm.pdf}};\end{tikzpicture}}
\end{document}